# Robust parametric generation of nonlinear magnonics for unconventional information processing

Moojune Song[1,2*], Alex Szymczak[1,3,4*,] Rachelle Rosiles[1], Pratap Kumar Pal[1,3,4], Jinho Lim[3,4], Kab-Jin Kim[2], Axel Hoffmann[3,4], Valentine Novosad[1,5] and Yi Li[1#]

[1]Materials Science Division, Argonne National Laboratory, Lemont, Illinois 60439, USA
[2]Department of Physics, Korea Advanced Institute of Science and Technology, Daejeon 34141, Republic of Korea
[3]Department of Materials Science and Engineering, The Grainger College of Engineering, University of Illinois Urbana-Champaign, Urbana, Illinois 61801, USA
[4]Materials Research Laboratory, The Grainger College of Engineering, University of Illinois Urbana-Champaign, Urbana, Illinois 61801, USA

***Abstract—***Magnons, the fundamental excitation of magnetic spins, exhibit rich nonlinear properties that are promising for unconventional information processing such as pattern recognition, reservoir computing, and neuromorphic computing. In this paper, we show that a magnetic delay line fabricated by a yttrium iron garnet (YIG) thin film can be used to excite robust nonlinear microwave magnon signals, called spontaneous mode, that are highly power-efficient and spectrally narrow, up to 25% of the pump power and down to 2 kHz in linewidth. We show the time-domain measurements of the spontaneous mode using an IQ-mixing technique, which allows us to analyzer the transient property during pump ramping. Furthermore, we show the capability of modulating the frequency of the spontaneous mode by modulating the pump power in the time domain. The results open up new potential for implementing information processing and communications with magnonics.

* These authors contribute equally to the work.
# Corresponding author: Yi Li, yili@anl.gov

## I. INTRODUCTION

Magnons, also known as spin waves, are collective excitations of exchange-coupled spins in magnetic materials [1]. Similar to acoustic wave, sound wave, and electromagnetic wave, magnons can also propagate in magnetic materials. However, in contrast to the linear frequency-wavevector dispersion relation for the other waves as $f = ck$ where $f$, $k$ and $c$ are the frequency, wavevector and velocity, magnons exhibit a much more complicated dispersion relationship [2] which can be approximately expressed as (small-$k$ limit):

$$f \cong f_0(B) + f_k(k) \tag{1}$$

Here, $f_0(B) = \gamma/2\pi\sqrt{B(B + \mu_0 M)}$ describes the uniform (Kittel) magnon mode frequency related to the magnetic field $B$ and magnetization $\mu_0 M$, with $\gamma/2\pi = 28$ GHz/T as the gyromagnetic ratio of spins. The second term $f_k(k)$ describes a nonlinear wavevector dependence contribution due to magnetic dipolar field. Eq. (1) brings up two unique properties of magnons over other linear-medium excitations. First, the magnon frequency is widely tunable by magnetic field $B$, which adds an independent control of frequency and bandwidths. Second, the nonlinear $f_k(k)$ dispersion introduces rich nonlinear phenomena in magnonics [3], such as 3-wave [4] and 4-wave [5] mixing, foldover dynamics [6], frequency comb [7], spin-torque auto-oscillation and the induced phase-locking and mutual synchronization [8], which opens up new opportunities in spin wave computing schematics [9], with examples of pattern recognition [10], reservoir computing [11], and neuromorphic computing [12].

Despite the rich physics, one major bottleneck of nonlinear magnonics is its weak performance due to the large magnetic damping, and the chaotic behaviors because too many nonlinear scattering pathways are generated at large power [13]. Thus, it is highly desirable to have a nonlinear magnonic process which is robust, power efficient, coherent and with low noise, and tunable, for implementing spin-wave computing. In this paper, we show that such a process can be achieved in a YIG thin-film delay line device using parametric excitations [14]. YIG is a canonical ferrite oxide with ultralow magnetic damping, high electrical resistivity, and wide frequency tunability, and has been widely used in microwave and RF technology [15]. High-quality YIG films ranging from tens of nanometers to tens of microns can be epitaxially grown on wafer-scale Gadolinium Gallium Garnet (GGG, $Gd_3Ga_5O_{12}$) substrates using liquid-phase epitaxy, providing material supply for industry applications. By injecting a rather weak pumping microwave drive, we demonstrate robust generation of a new spontaneous magnon mode, which has a different frequency from the pump, and with the frequency continuously tunable by changing the pump frequency or the magnetic field. In particular, using an IQ-mixing technique to down-convert the microwave spontaneous mode to MHz range, we show direct measurements of the spontaneous magnon mode in the time domain with an oscilloscope. The magnitude of the spontaneous mode voltage can reach up to 50% of the pump mode, leading to a power conversion efficiency of 25%.

## II. DEVICE CONFIGURATION

Figure 1(a-b) show the concept and configuration of the YIG delay line device. A pair of parallel coplanar waveguide antennas are fabricated on a YIG(100 nm) thin film stripe, with a separation of 10 μm. For the operation, an input

microwave is injected to one antenna and is converted to magnons in the YIG strip. The magnons will then propagate along the YIG strip towards the second antenna. Lastly, the magnons are converted back to microwave mode in the second antenna as the output. In addition, the magnon transmission band can be tuned by the magnetic field $B$ applying parallel to the antenna direction [14, 15]. Throughout this work, we perform the measurements at $B = 0.17$ T, where the YIG delay line exhibits a transmission band across 6.9-7.4 GHz.

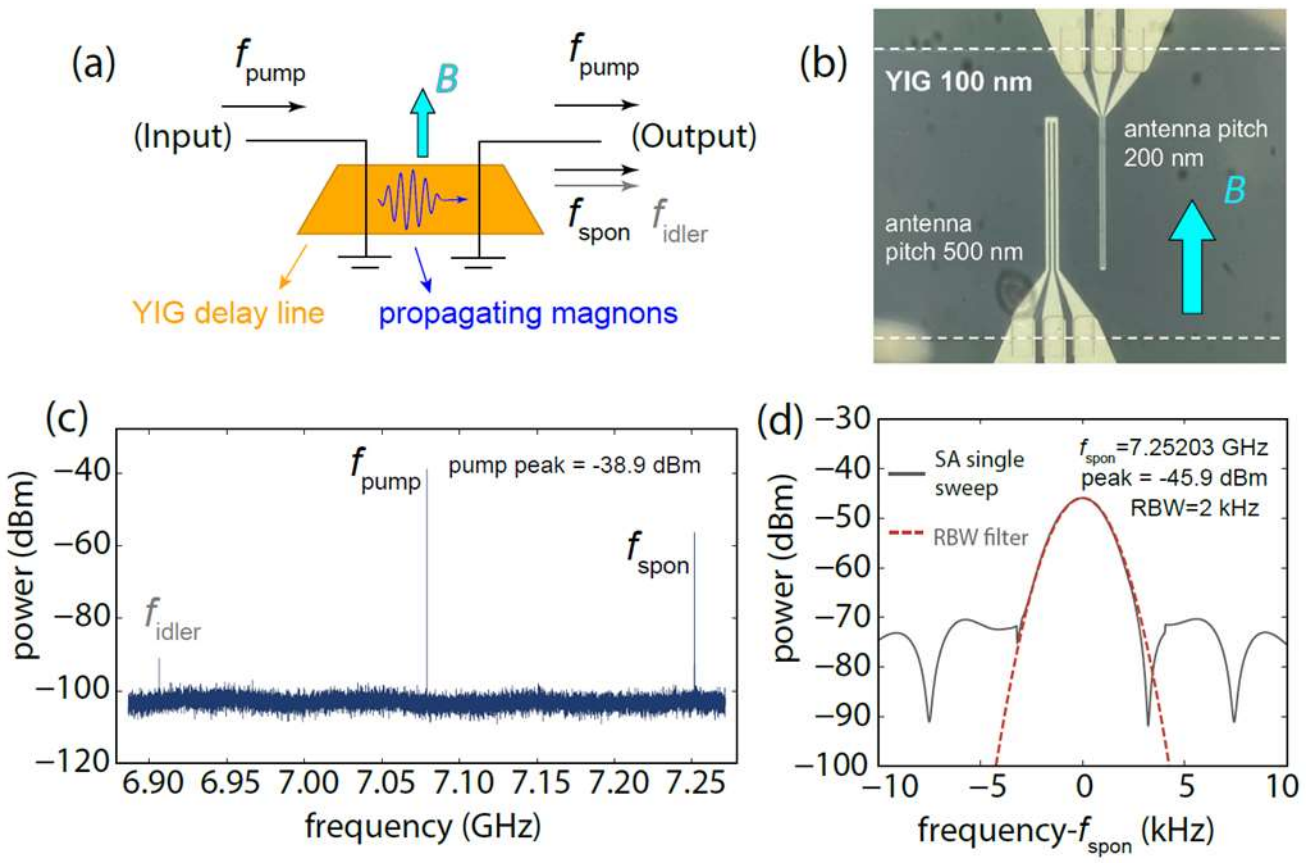

**Figure 1** (a) Illustration of the YIG thin-film delay line working principle, with one pump input from one port and three output tones (pump, spontaneous and idler modes) from the other port. (b) Optical microscope image of the YIG delay line. (c) Characteristic SA measurement of the YIG delay line with $f_{pump}$, $f_{spon}$ and $f_{idler}$ shown. (d) Zoom-in SA measurement of the $f_{spon}$ mode from (c).

Figure 1(c) shows the power spectrum of the YIG delay line with an input pump microwave at $f_{pump} = 7.08$ GHz and $P_{pump} = -16.5$ dBm, measured by a spectrum analyzer (SA). The pump power is around 5 dB higher than the nonlinear threshold of spin wave excitation in the YIG film. At high power, three sharp output signals can be measured, one at $f_{pump} = 7.08$ GHz as the pump mode, and the other two at $f_{spon} = 7.2503$ GHz and $f_{idler} = 6.9097$ GHz. The physical mechanism of the new signal generation is a four-wave mixing nonlinear process, where two magnons at $f_{pump}$ and with a wavevector of $k_p$ are converted to one spontaneous magnon mode with twice the wavevector ($2k_p$) and another idler magnon mode with nearly zero wavevector ($0k_p$). Both energy conservation ( $f_{idler} + f_{spon} = 2f_{pump}$ ) and momentum conservation are satisfied. This process is also known as parametric excitation; see our other work for more details [14]. In this work, we further extend the spontaneous mode generation efficiency by modifying the detecting antenna with half the width of the generation antenna for matching the spontaneous mode wavevector at $2k_p$. In the SA measurement, the spontaneous mode power is only 10 dB lower than the pump mode, yielding a power conversion efficient of 20%.

## III. IQ-MIXING MEASUREMENTS

In order to separate the spontaneous mode from the pump mode in the output signal, we use an IQ mixer [16] to down-convert the spontaneous mode tone to low frequency, and measure the signal using an Tektronix TDS 3052B oscilloscope. Figure 2(a) shows the circuit configuration. The output signal from the YIG delay line containing both the pump ($f_{pump}$) and the spontaneous ($f_{spon}$) modes is sent to the radio frequency (RF) port of the mixer. A reference signal is set as $\Delta_{IF} = 1$ MHz below $f_{spon}$ and is sent to the local oscillator (LO) port of the mixer. After mixing, the spontaneous mode signal is converted to a 1 MHz sinusoidal signal, which is sent to the oscilloscope from the intermediate frequency (IF) port. The pump signal, which has a frequency difference of over 150 MHz from $f_{spon}$, will be filtered by the oscilloscope by setting a low bandwidth. The amplitude $r(t)$ and the phase $\varphi(t)$ of the spontaneous mode can be calculated as: $r(t) = \sqrt{I^2(t) + Q^2(t)}$ and the $\varphi(t) = \theta(t) - \Delta_{IF}t$, where $\theta(t) = \tan^{-1}[I(t)/Q(t)]$. Similar techniques have been used for magnon tomography characterization [17]. Figures 2(b-d) shows the measured waveform of $I(t)$, $r(t)$, and $\varphi(t)$, for 1000 μs, with the zoom-in comparison of $I(t)$ and $Q(t)$ shown in the inset of Fig. 2(b). The signals of $I(t)$ and $Q(t)$ have a 90 degree phase difference. The spontaneous mode has a high-frequency amplitude noise, seen as a high-speed fluctuation in Fig. 2(c). The phase noise contains both a high-frequency component and low-frequency drifting, as can be seen in Fig. 2(d). This is mainly due to the environmental change, such as mechanical vibration, and magnetic field drift.

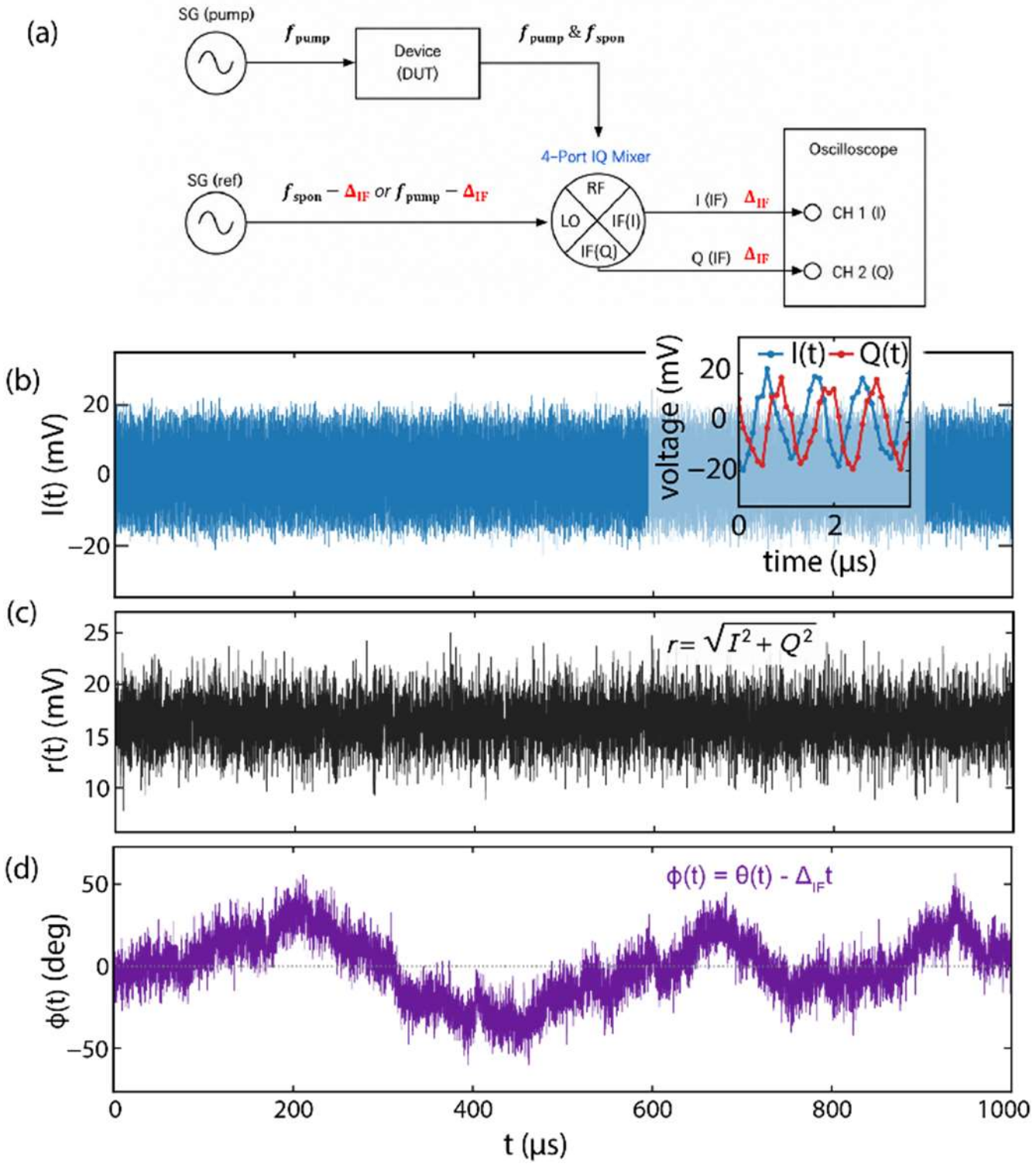

**Figure 2** (a) Illustration of the IQ-mixing oscilloscope measurements. (b) Oscilloscope trace of the $I(t)$ compoentn of the spontaneous mode as generated by a CW pump in Figs. 1(c-d). *Inset*: zoom-in comparison of $I(t)$ and $Q(t)$. (c) Extracted amplitude $r(t)$ and (d) extracted phase $\varphi(t)$ from the IQ measurements in (b).

## IV. REAL-TIME RESPONSE

To further explore the real-time response of the spontaneous mode, we switch the continuous wave pump excitation to pulse excitation. Figure 3 shows the oscilloscope measurement results. The responses of the pump tone ($f_{pump}$) and spontaneous tone ($f_{spon}$) are measured and compared in Fig. 3(a) and (b), respectively, in terms of $I(t)$ for a 15 μs pump pulse. To measure the pump tone, we simply switch the LO input tone from $f_{spon} - \Delta_{IF}$ to $f_{pump} - \Delta_{IF}$. This time we use a higher $\Delta_{IF}$ value as $\Delta_{IF} = 10$ MHz which is reflected by the oscillation period in Fig. 3. (a) and (b). The reason is to have a higher bandwidth for observing the transient response of how the pump and spontaneous modes grow and decrease in time. To better compare their responses, we also plot the extracted amplitude $r(t)$ as calculated from $I(t)$ and $Q(t)$ in Figure 3(c). The pump tone (blue) quickly rises from zero to the maximum amplitude after the pump pulse is applied. The spontaneous mode (red), on the other hand, gradually grows to its maximum amplitude 700 ns after the pulse initiation. It can be also observed that the pump tone also experiences a slight ramp-down regime within the same 700 ns window. This shows that the generation of the spontaneous mode is a nonlinear process, requiring the pump tone to slowly trigger the 4-wave mixing process that leads to the growth of the spontaneous mode. This process also reflects the nature of *spontaneous* dynamics, which usually involves a feedback process and requires an initial trigger to grow. In our case, this can be explained as: the pump fully compensates the damping of the spontaneous mode, leading to the amplification of thermal noise and the growth of the spontaneous mode to the point where the gain from the pump is in balance to the magnon damping from the material, similar to the process of a spin-torque nano-oscillator.

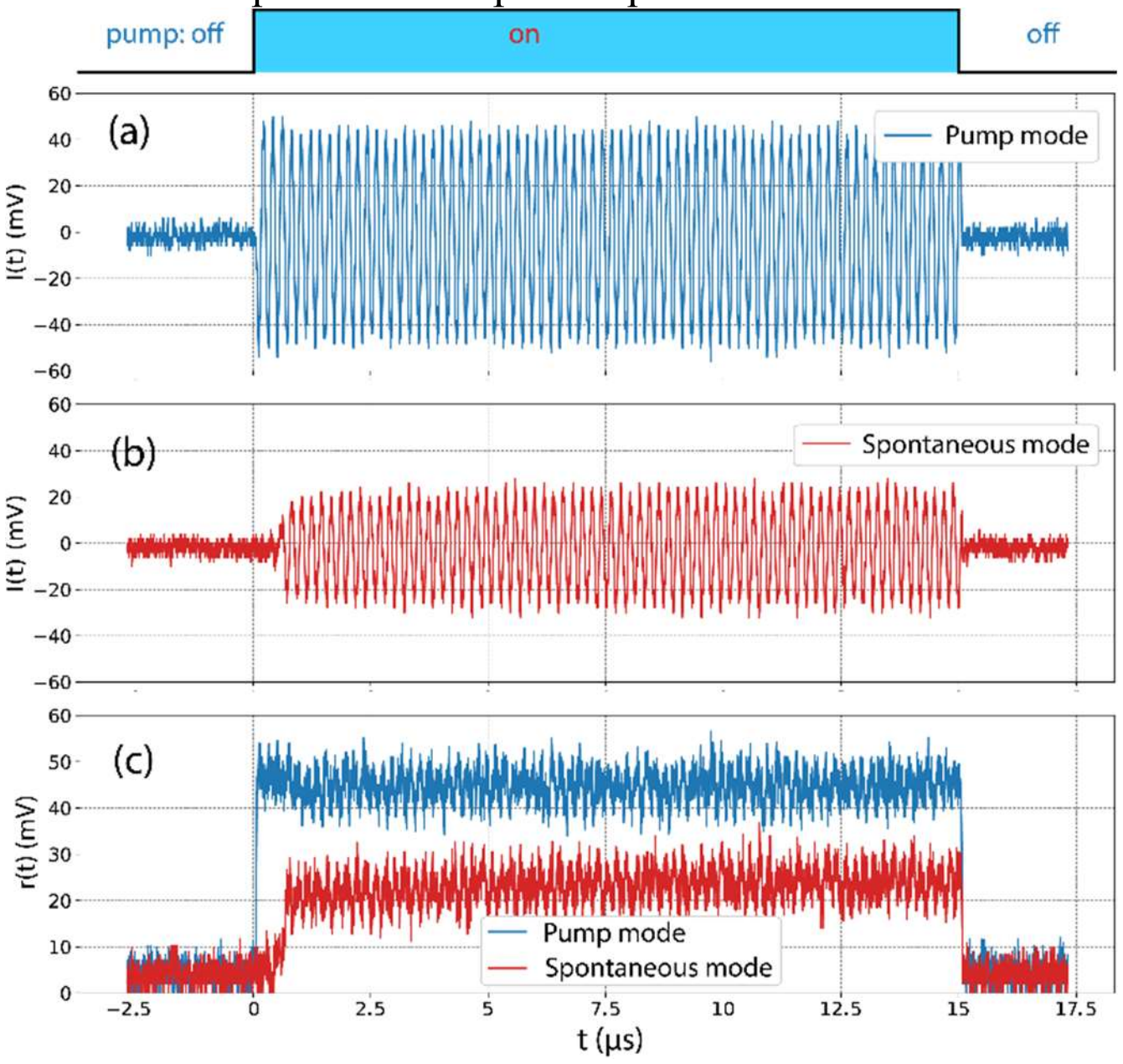

**Figure 3** (a-b) Oscilloscope trace of $I(t)$ for (a) the pump tone and (b) the spontaneous mode measured from a 15-μs pulse pump input, with $P_{pump} = -16.5$ dBm. (c) Extracted $r(t)$ for the pump and the spontaneous mode as plotted in comparison.

We also highlight the strong amplitude and low noise level of the spontaneous mode as measured in real time. Shown in Fig. 3, the pump mode and the spontaneous mode exhibit an amplitude of 23 mV and 45 mV, respectively, meaning that the spontaneous mode has an amplitude reaching 50% of the pump mode, or an output power reaching 25% of the pump mode. This is highly power efficient, orders of magnitude more efficient than most other nonlinear dynamic systems. In addition, we point out the similar amplitude fluctuations for the pump mode and the spontaneous mode, as compared with the noise trace before $t = 0$ μs and after $t = 15$ μs, meaning that there is no significant additional noise added to the spontaneous mode and the amplitude fluctuation mainly comes from the equipment measurements. The power ratio is close to the SA measurements in Fig. 1(c) and (d) that yields a power ratio of 7 dB or 20%. The low noise level of the spontaneous mode also agrees with the narrow spectral linewidth from the SA measurements in Fig. 1(d).

## V. NONLINEAR FREQUENCY MODULATION

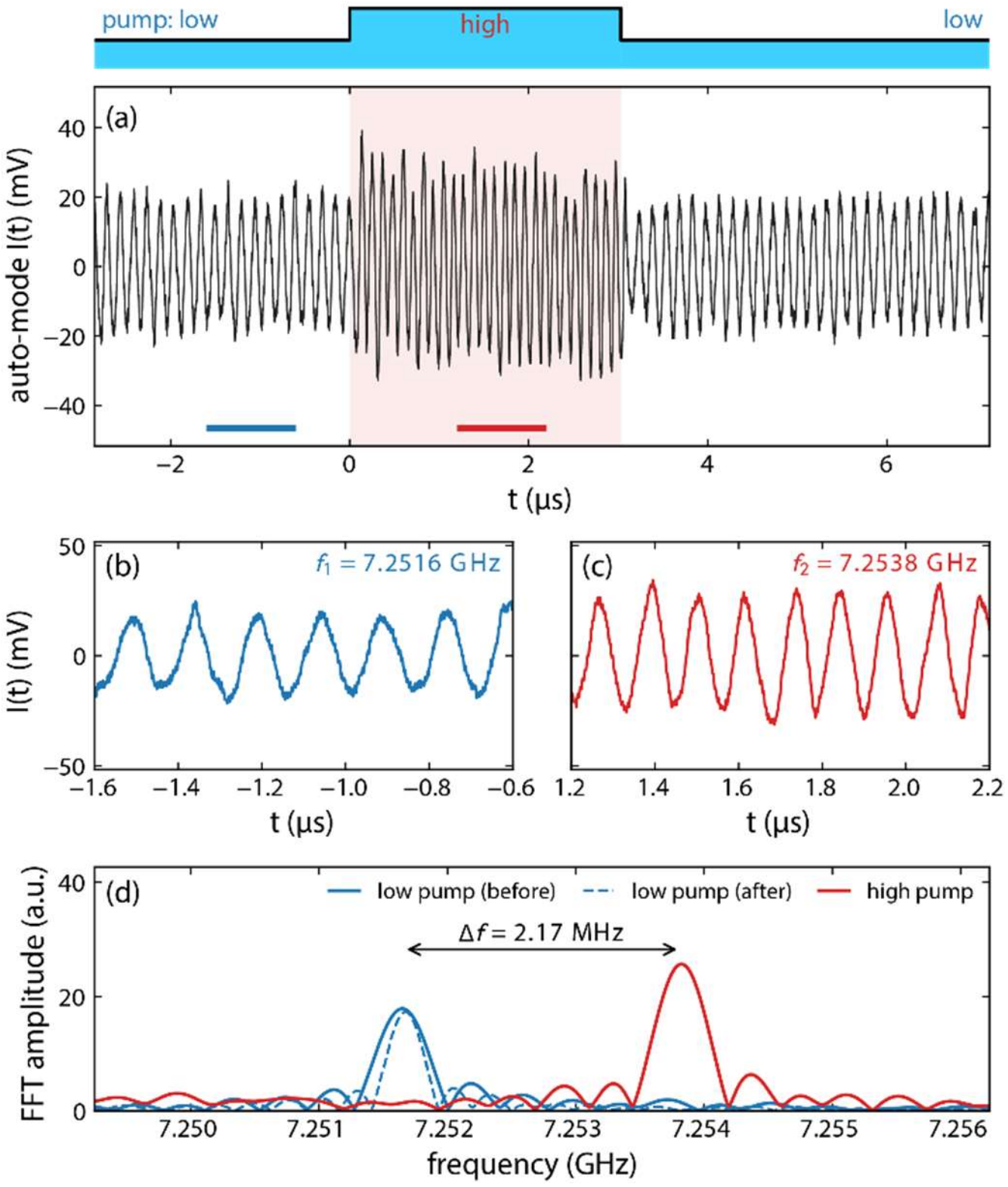

**Figure 4** (a) Oscilloscope trace of $I(t)$ for the spontaneous mode measured from a 3-μs pulse pump modulation input, with $P_{pump}$ modulated from $-16.5$ dBm to $-14.5$ dBm and back to $-16.5$ dBm. (b-c) Zoom-in trace of (a) for (b) the first low pump regime and (c) the middle high pump regime. (d) FFT of the three pump power regimes.

To show the nonlinear property of the spontaneous mode, we show the real-time measurements of frequency modulation by modulating the pump power. Shown in our prior work [14], the spontaneous mode shows nonlinear frequency change as a function of pump input. Figure 4 shows the down-converted oscilloscope trace when the pump power is modulated from $P_{pump} = -16.5$ dBm at $t = 0$ μs to $-14.5$ dBm, and back to $-16.5$ dBm at $t = 3$ μs. In Fig. 4(a), the spontaneous mode responses almost immediately with the pump power modulation and shows a larger output amplitude. In addition, the frequency of the spontaneous mode is also modified from 7.2516 GHz to 7.2538 GHz, with a frequency difference of 2.2 MHz. The frequency difference can be illustrated by the zoom-in traces in Fig. 4(b) and (c) for the low and high pump powers, respectively. In Fig. 4(b), the oscilloscope trace shows 6.5 oscillation periods within 1 μs, whereas in Fig. 4(c) the trace shows around 8.7 oscillation periods within 1 μs, showing a frequency difference of $2.2/1$ μs $= 2.2$ MHz.

Furthermore, we show the Fast Fourier Transform (FFT) of the three trace sections in Fig. 4(a). The FFT peak starts from a low frequency at 7.2516 GHz (blue solid trace) at low pump, shifts to a higher frequency by 2.2 MHz (red solid trace) at high pump, and returns back to 7.2516 GHz (blue dashed trace) at low pump. The frequency modulation is highly robust, with repeatable frequency before and after pump power modulation, and with fast response time. We also point out that the frequency and amplitude response is much faster than the spontaneous mode initiation process in Fig. 3(c). This is because the feedback process has already been established when the spontaneous mode is on, and the initiation time from thermal noise to stable spontaneous mode is no longer needed.

## VI. CONCLUSION

In this work, we present a robust microwave mode generation in a YIG delay line by nonlinear parametric pumping. The physical process, which is also known as four-wave mixing, creates a pair of sharp microwave modes symmetrically distributed at the two sides of the pump frequency. The higher-frequency mode, defined as the spontaneous mode, can be efficiently generated, up to 20% of the pump output power measured by SA, and up to 25% of the pump output power measured by oscilloscope. The spectral linewidth is less than 2 kHz with CW excitation. We further show that the spontaneous mode can be quickly generated in real time with a pulse pump excitation, with 700 ns onset time. By modulating the pump power, we show that both the amplitude and frequency of the spontaneous mode can be quickly modulated, with negligible onset time.

Our results offer a new schematics in a simply on-chip magnetic device that can robustly generate a nonlinear microwave mode controllably with strong power and narrow linewidth, along with abundant nonlinear properties that has been discussed elsewhere. The new device schematic may provide a solution for implementing many spin-wave based reservoir computing, neuromorphic computing, and pattern recognition with order-of-magnitude better output performance.

## ACKNOWLEDGMENT

All research work, including sample preparation, microwave characterization, and data analysis, were primarily supported by the U.S. DOE, Office of Science, Basic Energy Sciences, Materials Sciences and Engineering Division under contract No. DE-SC0022060. The lithographic patterning and fabrication of the device, performed at the Center for Nanoscale Materials, a U.S. Department of Energy Office of Science User Facility, was supported by the U.S. DOE, Office of Basic Energy Sciences, under Contract No. DE-AC02-06CH11357. K.-J.K. acknowledges the support from the NRF (RS-2025-25460858) and the Air Force Office of Scientific Research under award number FA2386261B004. M. S. was supported by the Quantum Information Research Support Center, funded through the NRF (RS-2023-NR057243).